\documentclass{iopconfser}

\usepackage{graphicx}
\usepackage{amsmath}
\usepackage{booktabs}
\usepackage{url}
\usepackage{microtype}
\usepackage{float}
\usepackage{color}

\newcommand{\angstrom}{\AA ngstr\"om}

\newcommand{\vod}{\mathrm{VOD}}
\newcommand{\aer}{\mathrm{aer}}
\newcommand{\mol}{\mathrm{mol}}
\newcommand{\ndf}{\mathrm{ndf}}

\newcommand{\mg}[1]{\textcolor{black}{#1}}

\begin{document}

\title{Development of a LIDAR data processing software suite for the Cherenkov Telescope Array Observatory}

\author{M. Gaug$^{1}$, P. J. Bauz\'a-Ruiz$^{1}$, A. Campoy-Ordaz$^{1}$, M. Doro$^{2}$, O. Blanch$^{3}$, G. Vasileiadis$^{4}$, P. Brun$^{4}$, O. Gabella$^{4}$ and S. Rivoire$^{4}$ }

\affil{$^1$Universitat Aut\`onoma de Barcelona and CERES-IEEC, 08193 Bellaterra, Spain\\
$^2$University of Padova and INFN, Sezione di Padova, I-35131 Padova, Italy\\
$^3$Institut de Fisica d’Altes Energies (IFAE), 08193 Bellaterra, Spain\\
$^4$University of Montpellier 2, LUPM, Montpellier, FR34095, France}

\email{markus.gaug@uab.cat}

\begin{abstract}
The LIDAR Pre-Processing software (LPP) converts Lidar data into quality-controlled atmospheric products for the Cherenkov Telescope Array Observatory (CTAO). We describe here its logical chain and graphical interface, with an example analysis carried out on Montpellier Raman LIDAR (MRL) test data that features a \mg{water} cloud with strong optical extinction.  With several algorithmic improvements over past presentations of the LPP \mg{and the implementation of a multiple-scattering correction scheme}, the cloud layer could be  reconstructed independently with two elastic lines and one Raman line. The vertical optical depth (VOD) obtained from Raman inversion results in \mg{$1.07\pm0.01$}, where the uncertainty has been obtained by varying filter windows and polynomials, whereas iterative Klett inversions of the elastic lines yielded \mg{$1.003\pm 0.007$} at 355~nm and \mg{$0.89\pm 0.06$} at 532~nm.  The software has achieved a range resolution of 400~m FWHM for the Raman line and better than 100~m for the two elastic lines. 
The obtained differences in VOD are \mg{marginally significant}
and may be attributed to a set of remaining hardware issues, typical for this type of test data \mg{and residual model-dependent biases of the multiple-scattering correction}. 
Nevertheless, the results demonstrate the readiness of a common, uncertainty-aware analysis chain specifically designed for the CTAO Raman LIDARs.
\end{abstract}

\section{Introduction}

Imaging Atmospheric Cherenkov Telescopes (IACTs) use the atmosphere as part of their calorimeter for the detection of very-high-energy gamma rays. While they observe the Cherenkov light produced by particle showers in the air -- initiated by very-high-energy gamma rays -- that light gets attenuated by aerosols and clouds, among others. For this reason, the Cherenkov Telescope Array Observatory (CTAO) requires rapid, range-resolved extinction measurements along the observing direction at wavelengths characteristic for the observed Cherenkov spectrum.  The analysis must correct for additional extinction within strict accuracy  requirements~\cite{Bauza2025,Prester2024} and quantify the uncertainty after correction, which gets passed to the atmospheric calibration chain~\cite{GaugSPIE:2026}.

To this aim, two groups have developed Raman LIDAR prototypes~\cite{Ballester:2025,Brun:2026,Vasileiadis:2025} -- one for operation in the CTAO Northern hemisphere site (Barcelona Raman LIDAR --BRL) and one for the the CTAO Southern hemisphere site (Montpellier Raman LIDAR -- MRL) -- 
that operate at 355~nm and 532~nm and capture also the nitrogen Raman wavelengths of 387~nm and 607~nm. Both prototypes have been evaluated during test campaigns at the Observatory del Roque de los Muchachos (ORM)~\cite{Bauza2025} and the Observatoire de Haute-Provence (OHP)~\cite{Brun:2026} and are now in their final design phases heading toward a Critical Design and Manufacturing Review (CDMR) in November of this year. After completing successfully this gateway review, both systems will be delivered as in-kind contributions to the CTAO. 

The Lidar Pre-Processing (LPP) software suite is being developed as a common delivery for the pre-analysis of the future data taken by both Raman LIDARs~\cite{GaugSPIE:2026}. It combines raw-data validation, robust background estimation, dead-time correction, signal gluing, dynamic rebinning, molecular fits, automated layer finding and inversion,  the calculation of extinction profiles with strict requirements on the accuracy of the optical depth, the range resolution and the accuracy of the \AA ngstr\"om exponents (AE) retrieved for individual layers, respectively~\cite{Bauza2025}. 
Here we concentrate on these requirements for a single cloud layer observed by the MRL during its recent test campaign at OHP~\cite{Brun:2026,Vasileiadis2026}, rather than the earlier BRL data presented in~\cite{Bauza2025}.

Furthermore, we will concentrate on Savitzy-Golay (SG)~\cite{Savitzky1964} filter stability and the needed inclusion of an explicit treatment of asymmetric uncertainties. 

\section{LPP architecture and operator interface}

\begin{figure}[H]
\centering
\includegraphics[width=0.84\textwidth]{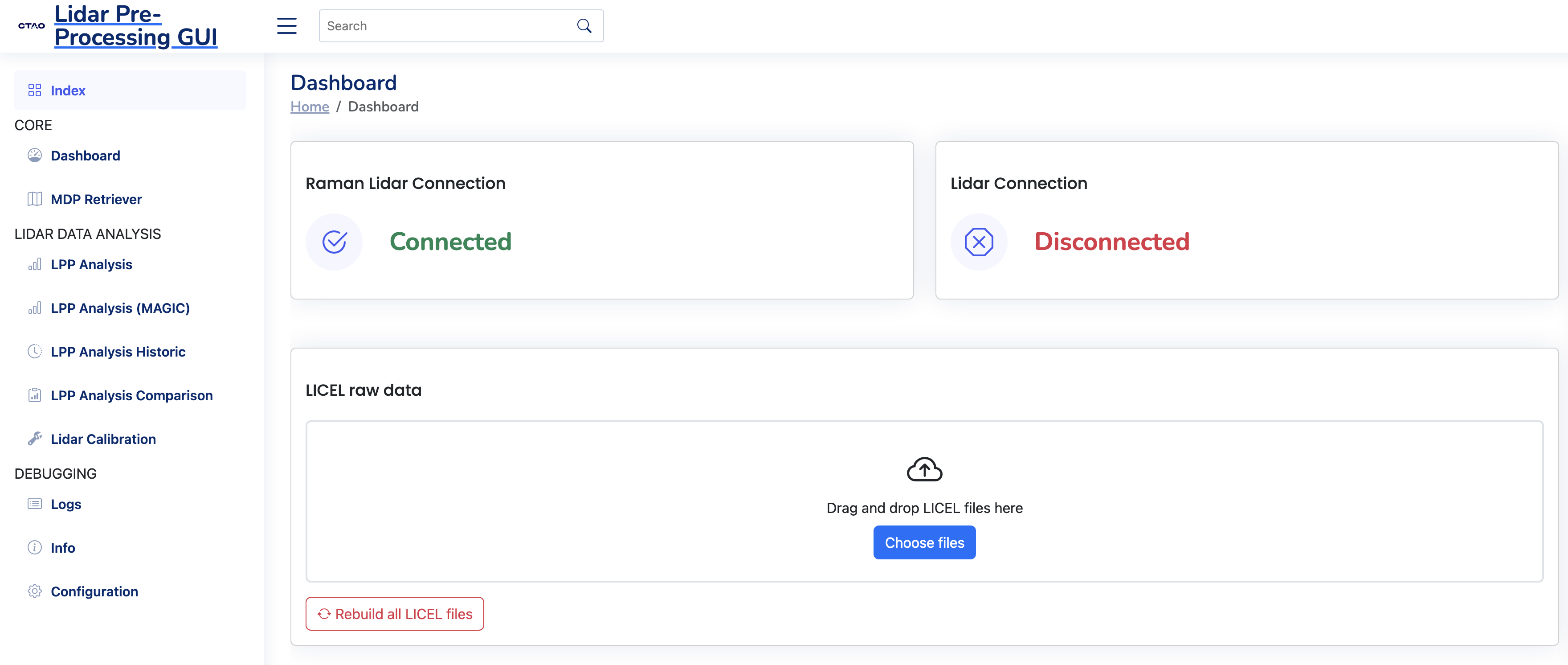}
\caption{LPP interface with connection state, file ingestion and analysis tools.}
\label{fig:layout}
\end{figure}

The LPP separates the user-facing service from the numerical back end. The web interface accepts Licel files\footnote{\url{https://licel.com/raw_data_format.html}}, reports connection state, exposes configuration and logs, and provides routine, historical and comparative analyses. The back end converts files to FITS format,  and performs channel-level checks and executes the reconstruction in the background. It also maintains a database with all converted files and their main reconstruction results plus logging and error handling.  Figure~\ref{fig:layout} shows the landing page with the web interface that allows to drag and drop Licel files for conversion and further analysis. Many of the front-end facilities are, however, also available directly from the back end, such as automatic conversion of files that are moved into a dedicated raw-files directory. 
 
\begin{figure}[H]
\centering
\includegraphics[width=0.65\textwidth]{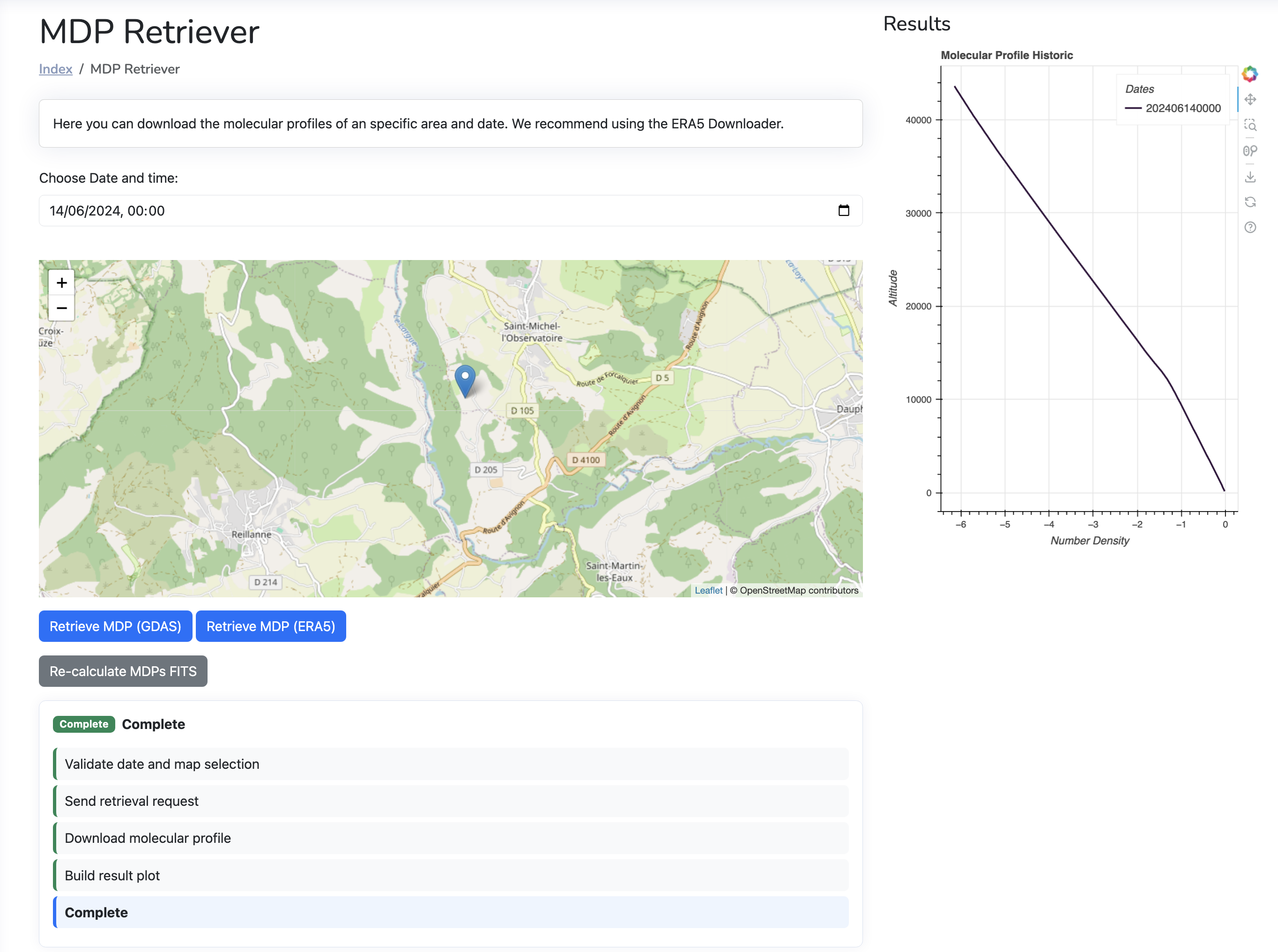}
\begin{minipage}[b]{0.34\textwidth}
\centering
\includegraphics[width=0.99\textwidth]{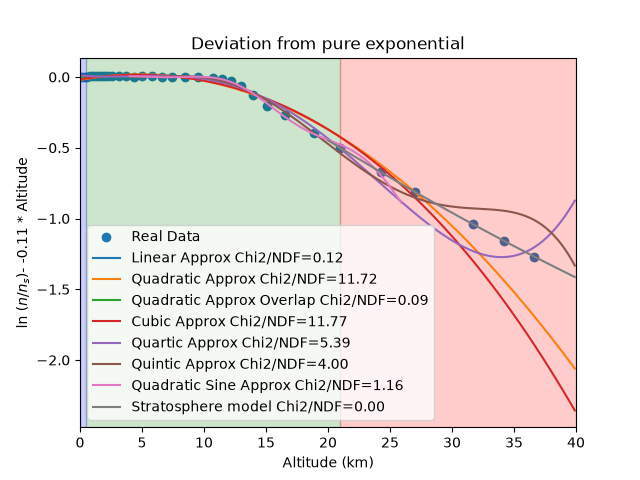}
\includegraphics[width=0.99\textwidth]{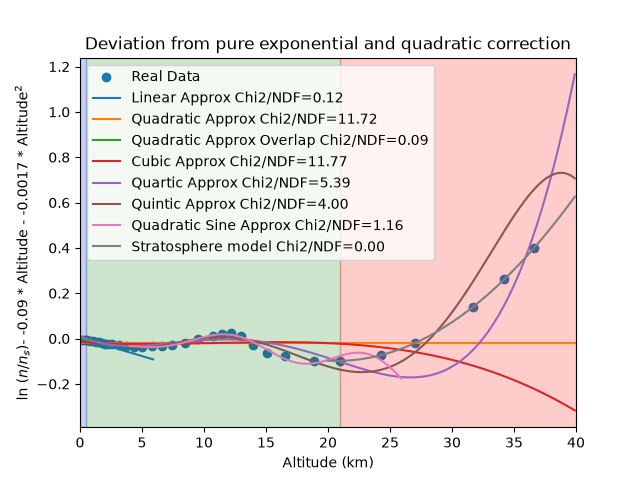}
\end{minipage}
\caption{Left: MDP retriever for selecting time, location and the GDAS or ERA5 source. Center: after successful download, the density profile is shown. Right: the LPP fits the profile to a set of functions developed in~\protect\cite{Fruck:2022}. The upper shows the deviation of the logarithm of numerical density and fit functions from a linear fit, on the lower part to a quadratic fit. The coloured regions denote where the linear approximation is used (blue), the quadratic sine approximation (green) and the stratosphere model (red). Without any tuning of this particular data set, the fits reach an accuracy considerably better than 2\% across the entire altitude range. }
\label{fig:mdp}
\end{figure}

Molecular profiles are required for reference fits, layer detection and inversion. The integrated Molecular Density Profile (MDP) retriever allows to select a position on the map and a corresponding time and downloads ERA5~\cite{Hersbach2020,Hersbach:2023a} or GDAS\footnote{\url{https://www.ready.noaa.gov/gdas1.php}} data, and converts pressure levels, temperature and geopotential height to density profiles on an altitude grid above sea level grid, which is then fitted using the functions introduced in \cite{Fruck:2022} for that purpose. Figure~\ref{fig:mdp} shows the LPP's web interface for the MDP retriever. Under normal conditions, however, the retriever runs completely in the background and downloads and fits profiles whenever a missing data set is detected.  

Before inversion, LPP rejects missing channels, checks photon-counting occupancy and searches for periodic interference. Trimmed background samples suppress large excursions, and their range is shortened until its variance is compatible with photon statistics, see~\cite{Bauza2025} for details. Analogue and photon-counting signals are combined with a sliding $\chi^2$ method or a likelihood fit including gain, efficiency, dead time and background improving on the recipe develoved in~\cite{Veberic2012}. Dynamic rebinning widens dynamically low-signal intervals. Throughout all these steps, statistical uncertainties are propagated through the analysis steps, in an asymmetric manner, starting with Garwood's confidence intervals for true expected photon counts given a measured quantity~\cite{Garwood1936}. 
For a photon count $N_i$, the symmetric approximation $N_i\pm\sqrt{N_i}$ is inaccurate at low counts. LPP constructs the central 68.3\% Garwood interval,
\begin{equation}
 [\mu_{i,L},\mu_{i,U}]
 =\left[\frac{1}{2}\chi^2_{2N_i,\,0.1587},
         \frac{1}{2}\chi^2_{2(N_i+1),\,0.8413}\right],
 \qquad
 \sigma_{i,-}=N_i-\mu_{i,L},\quad
 \sigma_{i,+}=\mu_{i,U}-N_i \quad,
\label{eq:garwood}
\end{equation}
where $\chi^2_{n,q}$ denotes the $q$-quantile of a $\chi^2$-distribution of $n$ degrees of freedom. 
These one-sided uncertainties are propagated through background subtraction, dead-time correction, gluing and the logarithm of range-corrected signal $\mathcal{S}_i=\ln(R_i^2\mathcal{R}_i)$.

\section{Improved filtering with asymmetric uncertainties}

The conventional Savitzky–Golay (SG) filter used in \cite{Bauza2025} performs an unweighted least-squares polynomial fit within a moving window and evaluates either the fitted polynomial or one of its derivatives at the centre of that window. For equally spaced data, this procedure is equivalent to applying a fixed set of convolution coefficients determined solely by the window length, polynomial order, and derivative order. 

The new filters based on least-squares polynomial fitting introduced in this work retain the same basic concept of local polynomial smoothing and differentiation, but allow non-equidistant range sampling, define the window by a physical range interval, and explicitly account for heteroscedastic and asymmetric measurement uncertainties. The residual of each point is normalized by either its lower or upper uncertainty, $\sigma_-$ or $\sigma_+$, according to the sign of the residual, and the resulting piecewise-defined nonlinear least-squares problem is minimized directly using scipy's \textit{least\_squares} library.  Thus, unlike the classical SG filter, the effective weights and hence the local filter coefficients depend on both the measurement uncertainties and the measured data themselves. Whereas weighted least-squares and maximum-likelihood approaches have independently been shown to improve LIDAR extinction retrieval in the presence of non-uniform measurement uncertainties \cite{Rocadenbosch:1998,Eberhard:2017}; the asymmetric-error treatment adopted here combines these two concepts.


For laser wavelength $\lambda_0$, Raman wavelength $\lambda_R$ and aerosol \angstrom{} exponent $k$, and the logarithm of range-corrected signal $\mathcal{S}$ of the Raman wavelength $\mathcal{S}_{\lambda_R}$, the LPP evaluates~\cite{Ansmann1992}
\begin{equation}
 \alpha_{\aer}(\lambda_0,h)=
 \frac{\dfrac{\mathrm d}{\mathrm dh}\left[\ln n(h)-\mathcal{S}_{\lambda_R}(h)\right]
 -\alpha_{\mol}(\lambda_0,h)-\alpha_{\mol}(\lambda_R,h)}
 {1+(\lambda_0/\lambda_R)^k} \quad,
\label{eq:raman}
\end{equation}
where $\alpha_{\aer}$ is the local aerosol  extinction coefficient and $n_h$ is the molecular density profile, obtained from the fits shown in Fig.~\ref{fig:mdp}. The  molecular extinction coefficient $\alpha_{\mol}$ is calculated from Rayleigh scattering theory (in this case, using Eq.~9 of \cite{Fruck:2022}, multiplied with the molecular lidar ratio). 
The asymmetric-error local polynomial filter
fits a local polynomial to $\dfrac{\mathrm d}{\mathrm dh}\left[\ln n(h)-\mathcal{S}_{\lambda_R}(h)\right]$, which is particularly sensitive to high-frequency fluctuations~\cite{Iarlori:2015}.

\section{Multiple-scattering corrections}

\mg{%
Given the relatively large receiver fields of view (RFOV) diameters of 4.4~mrad for BRL and MRL, multiple-scattering (MS) contributions to the LIDAR return signals are expected to become significant for aerosol and cloud-layer optical depths larger than about 0.3~\cite{Bissonnette:2005,Wandinger:1998}. That is a considerably smaller threshold than the range of optical depths from 0 to 0.7, within which the LIDARs have to meet the  performance requirements established by CTAO~\cite{Bauza2025}. 
}

\mg{%
We have therefore implemented a hybrid  MS correction for isolated,
homogeneous cloud layers exceeding optical depths of 0.3. Defining the canonical MS signal enhancement as
$G_{\mathrm{MS}}=P_{\mathrm{total}}/P_{\mathrm{SS}}$, where  $P_{\mathrm{SS}}$ corresponds to the single-scattering  background-subtracted return signal expectation and $P_{\mathrm{total}}$ the expected total signal with contributions from all relevant scattering orders, the  logarithmic
range-corrected signal must get corrected before inversion according to
\begin{equation}
 \mathcal{S}_{\mathrm{SS}}(h)
 = \mathcal{S}_{\mathrm{meas}}(h)-\ln G_{\mathrm{MS}}(h) \quad,
\end{equation}
where $\mathcal{S}_{\mathrm{meas}}(h)$ is the measured logarithmic range-corrected and background-subtracted signal.  Note that only heights $h$ above the cloud base are affected, and $G_{\mathrm{MS}}(h)$ does not drop to zero at the cloud top, because of the strong peaks in forward-scattering directions of the aerosol, water droplets or ice crystals phase functions~\cite{Shcherbakov:2024} for light traversing the cloud from above it.
}

\mg{%
The correction scheme for the elastic lines uses a two-fold strategy: For the more complicated MS corrections within the cloud, we use the  empirical-model parameterization of
Shcherbakov et al.~\cite{Shcherbakov:2022}, with
$V(d)=a_1\arctan(a_2d)+a_3d$, where $d$ denotes penetration from cloud
base and the coefficients $a_i$ depend on particle type, mean extinction of the cloud, distance to cloud and RFOV. The coefficients are obtained from~\cite{Shcherbakov:2022} by logarithmic interpolation, except for the $4.4\,\mathrm{mrad}$ RFOV, which required
extrapolation beyond the tabulated values and a separate heuristic, which multiplies
$V$ by $(532\,\mathrm{nm}/\lambda)^p$ with a nominal choice of $p=1/2$, bracketed by $p=0$ and $p=1$. The signal enhancement is therefore reconstructed as $G_{\mathrm{MS}}(d) = 1+V(d)$. Given the nature of the iterative Klett inversion used in our analysis~\cite{Bauza2025}, it is important to note that this part of the correction only modifies the retrieved Lidar Ratio, but not the cloud's optical depth, which is obtained from molecular fits below and well above the cloud.
}

\mg{%
Above cloud top, molecular returns are treated with the small-angle
model of Eloranta~\cite{Eloranta:1998}, using the formulation presented
by Shcherbakov et al.~\cite{Shcherbakov:2024}. Scattering-order
contributions are integrated numerically, accounting for the RFOV,
beam divergence and a particle-dependent Gaussian forward-scattering
lobe, with its angular width scaled proportionally to wavelength.
Because the enhancement depends on the cloud's true optical depth, the elastic
correction is iterated: the measured signal is corrected, the upper
molecular normalization is refitted using the original asymmetric
uncertainties, and the optical-depth constraint is updated. The
iterative Klett inversion then uses the corrected signal and constraint
consistently. We have validated the Eloranta model output also against a concurring model from Malinka and Zege~\cite{MalinkaZege:2003}, but found only negligible differences in $V$ below the 2\% level. 
}

\mg{%
For Raman signals we implemented a  two-wavelength
extension of the Eloranta's model~\cite{Eloranta:1998}. It accounts for
particulate forward scattering at the emitted and Raman wavelengths
on the outgoing and return paths, respectively, together with a
single molecular Raman backscattering event\footnote{This scattering picture
is consistent with the Raman formulation of
Malinka and Zege~\protect\cite{MalinkaZege:2003}.}. This correction uses the corrected exciting-channel
cloud optical depth and is applied before filtering and differentiation.
}

\section{Application to Montpellier Raman LIDAR data}

\begin{figure}[H]
\centering
\begin{minipage}[t]{0.32\textwidth}\centering
\includegraphics[width=\linewidth,trim={0 0 0 1.5cm}, clip]{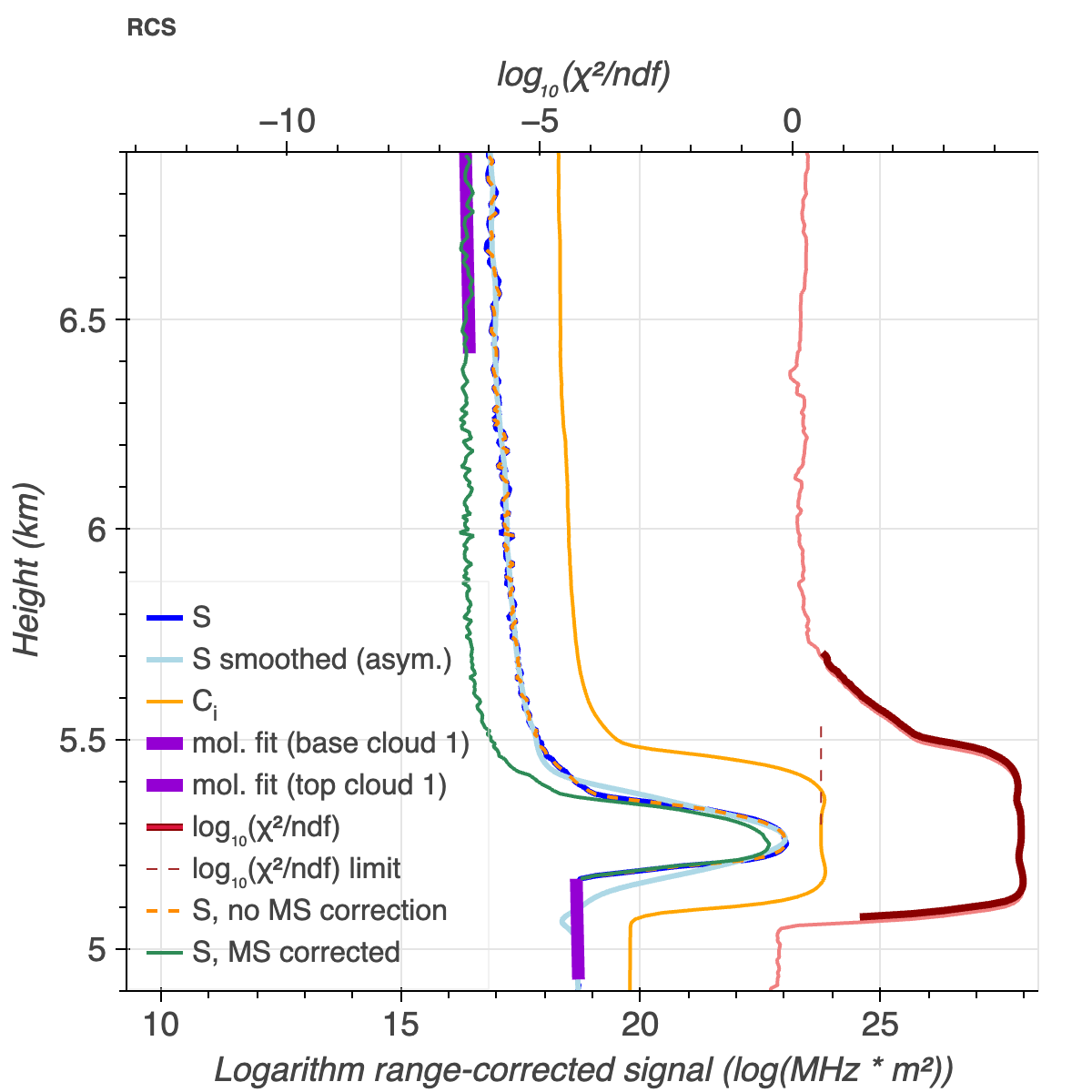}\\[-1mm]\textbf{(a)} 355~nm
\end{minipage}\hfill
\begin{minipage}[t]{0.32\textwidth}\centering
\includegraphics[width=\linewidth,trim={0 0 0 1.5cm}, clip]{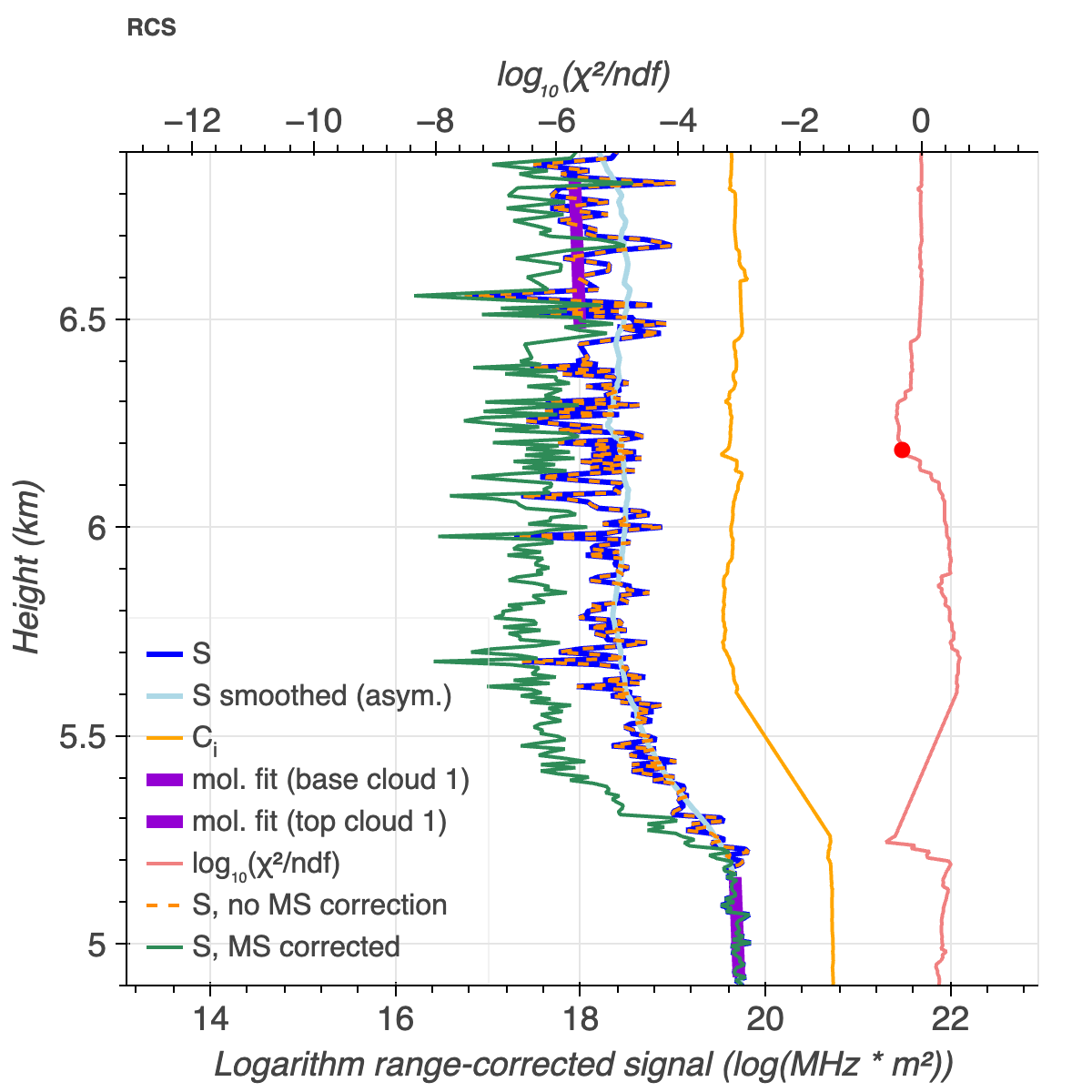}\\[-1mm]\textbf{(b)} 387~nm
\end{minipage}\hfill
\begin{minipage}[t]{0.32\textwidth}\centering
\includegraphics[width=\linewidth,trim={0 0 0 1.5cm}, clip]{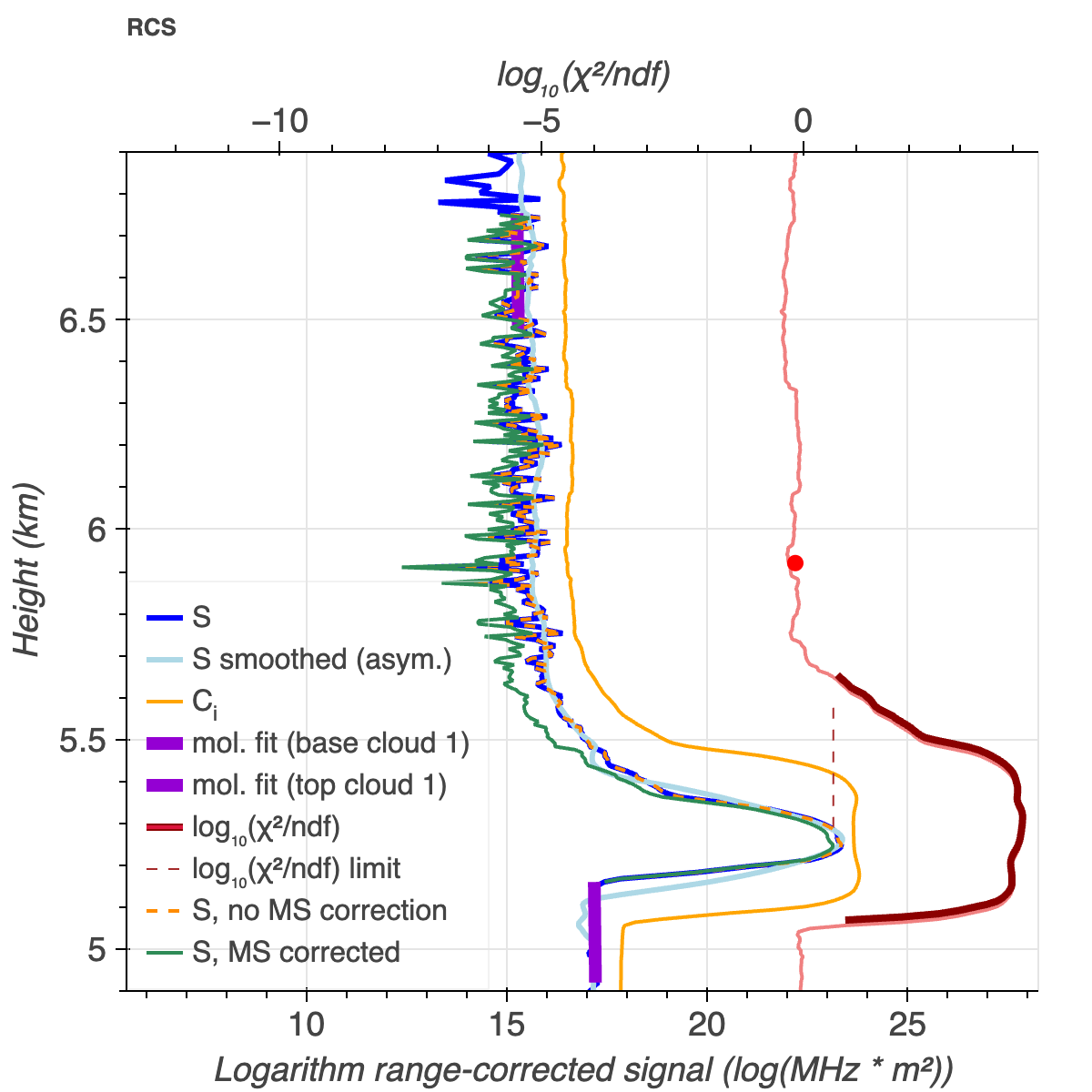}\\[-1mm]\textbf{(c)} 532~nm
\end{minipage}
\caption{Logarithmic range-corrected signals, \mg{with and without MS corrections,} from the OHP data set at (a) 355~nm, (b) 387~nm and (c) 532~nm. Dark blue shows the reconstructed signal $\mathcal{S}(h)$ and light blue the asymmetric-error local polynomial filter fit result using a filter window of 300~m for the elastic lines and 500~m for the Raman line, together with a polynomial of 3$^\mathrm{rd}$ order. Molecular fits are shown in purple, their fit constant $C_i$ and local fit $\chi^2/\ndf$ (see Eqs.~44 to~47 of \cite{Bauza2025}) are shown in yellow and red, respectively. The red dot denotes the transition from amplitude-based to photon counting signals after gluing. Note the different axis for  the $\chi^2/\ndf$ on top of the figures.}
\label{fig:rcs}
\end{figure}

Figure~\ref{fig:rcs} shows $\mathcal{S}(h)$ of  two elastic and one Raman line for a strong return around 5.2--5.4~km obtained on the night of June 13, 2024 at OHP with the MRL.  The noisier 387~nm Raman profile had been corrected for 0.5\% photon leakage from the 355~nm line, a hardware issue that affected that particular data set. 
An asymmetric-error local polynomial filter on $\mathcal{S}(h)$ is also shown for display purposes \mg{as well as those parts of $\mathcal{S}(h)$ for which an MS correction has been applied and the corrected signal after correction.}. 
The highlighted purple fits denote the end and start of the free troposphere below and above the cloud, respectively. These were used as boundaries for the iterative Klett inversion~\cite{Fruck:2022,Bauza2025} on the elastic lines and the inversion Eq.~\ref{eq:raman} of the Raman line.

To estimate the accuracy of the different signal inversions, we compare the Raman inversion using the \AA ngstr\"om exponent $k=0.35$ (retrieved from elastic signal inversion) with the iterated Klett inversions and test the uncertainty of Eq.~\ref{eq:raman} by producing filters with twenty odd window lengths, from about one half to twice the nominal Raman window, combined with polynomial orders 3 and 5. The 40 extinction and cumulative-VAOD profiles are summarized by point-wise median and the 0.16 to 0.84 interquantile range. 

\begin{figure}[H]
\centering
\begin{minipage}[t]{0.32\textwidth}\centering
\includegraphics[width=\linewidth]{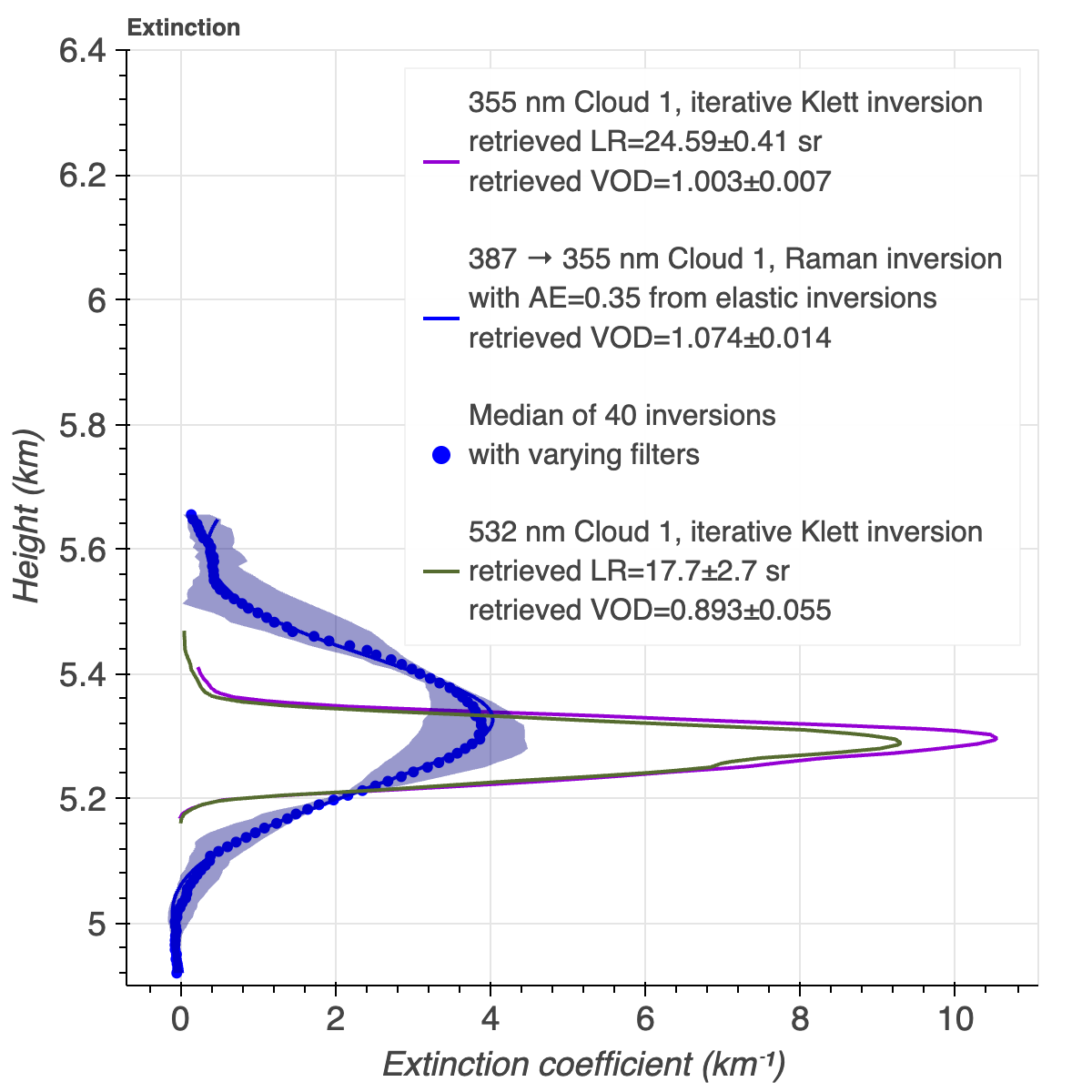}\\[-1mm]\textbf{(a)} Extinction
\end{minipage}\hfill
\begin{minipage}[t]{0.32\textwidth}\centering
\includegraphics[width=\linewidth]{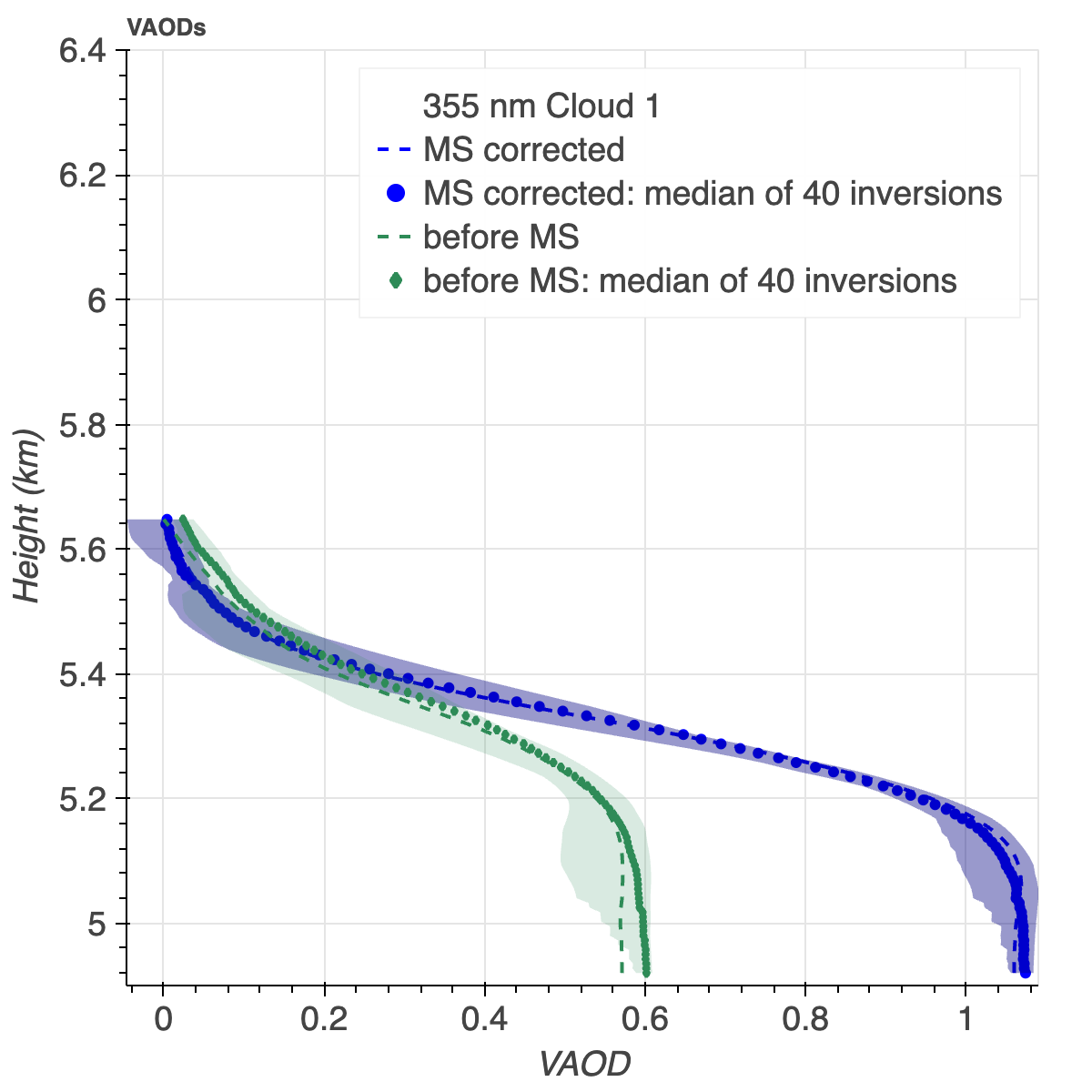}\\[-1mm]\textbf{(b)} Cumulative VAOD
\end{minipage}\hfill
\begin{minipage}[t]{0.32\textwidth}\centering
\includegraphics[width=\linewidth]{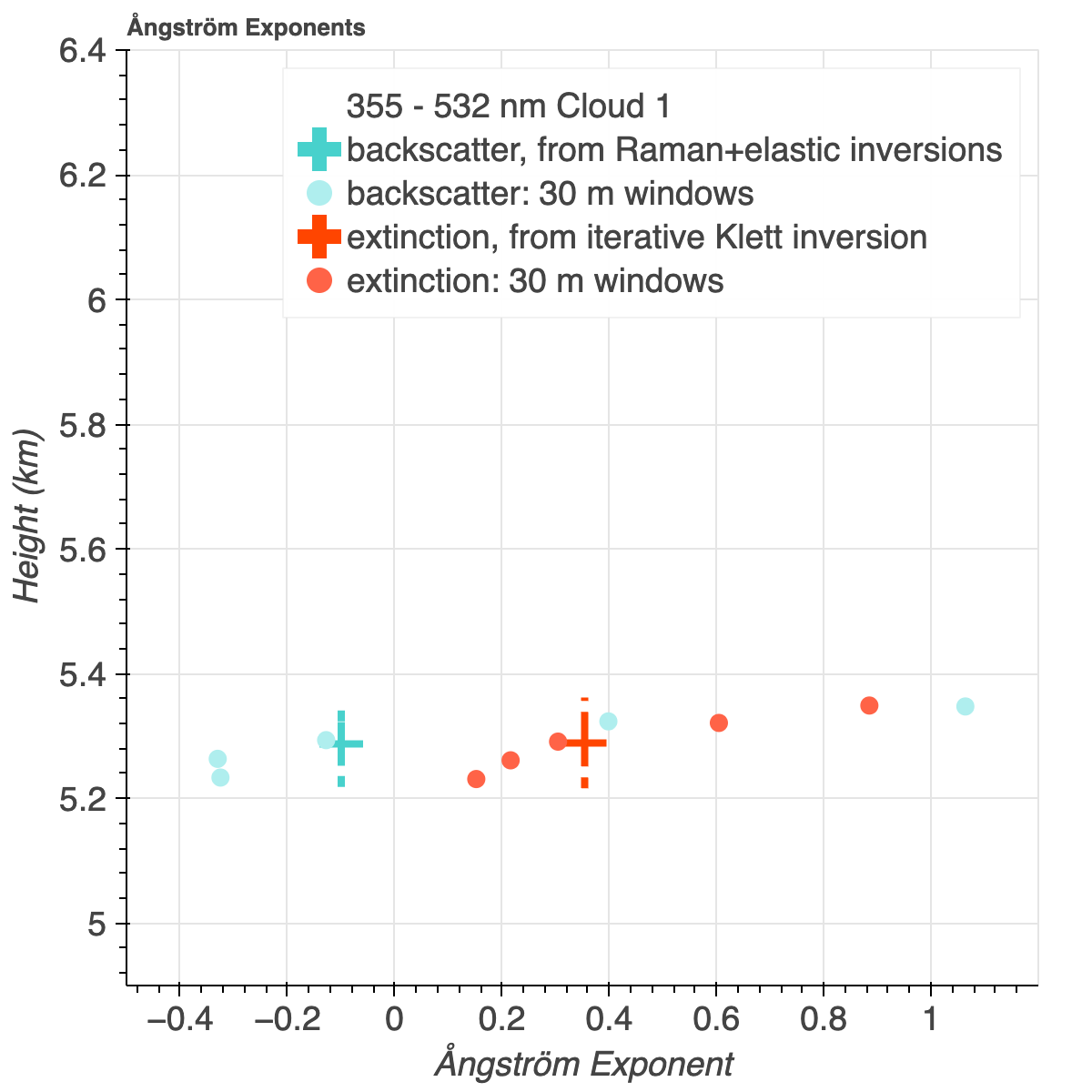}\\[-1mm]\textbf{(c)} \angstrom{} exponent
\end{minipage}
\caption{Aerosol extinction  (left), VAOD (centre) and \AA ngstr\"om exponent (right) products obtained \mg{after MS correction} for the cloud layer. 
No filter has been used for the elastic signal inversion. Note that the iterative Klett inversion provides also an average lidar ratio (LR) of the layer, assuming a homogenous cloud. A  500~m length filter result used for the 355/387~nm Raman inversion is shown as a blue line, the blue points reflect the median at each height of 40 inversions with different filter window lengths and polynomial orders. The shaded region around the median reflects the 0.16 to 0.84 interquantile range. The corresponding VAODs obtained from integrating the extinction profile from above are shown in the centre, \mg{where also results before MS corrections are shown for reference}. The \angstrom{} exponent profile on the right panel has been obtained from the two elastic lines using iterative Klett inversions, \mg{where the crosses denote the  \angstrom{} exponent of the full integrated cloud}. \mg{Backscatter \angstrom{} exponents have been derived from combined Raman and elastic inversions, see \cite{Bauza2025}.}}
\label{fig:products}
\end{figure}

The results are shown in Figure~\ref{fig:products}. 
The found low LIDAR ratios and \angstrom{} exponents near zero are compatible with a \mg{water cloud}. 
The Raman extinction profile is broader because its derivative requires stronger filtering, but the 40-inversion median follows the nominal result through the layer. Cumulative VAOD is more stable than differential extinction because local excursions integrate out, separating filter-induced structure from robust attenuation.

\section{Discussion}

\mg{We have searched the MRL test campaign data for a cloud, at or beyond the limits in terms of optical depth, but sufficiently similar to those expected in future CTAO atmospheric observations. In particular a data set was chosen that contains not more than one single,  clearly defined cloud layer, as expected at the future CTAO sites~\cite{Fruck:2022}. The selected cloud has an optical depth beyond  the limit at which CTAO science observations would remain feasible; comparable or poorer visibility would likely cause CTAO to suspend science data acquisition.
Nevertheless, the distinctness and strength of this feature allowed us to evaluate the accuracy of our different analysis methods under a representative worst-case scenario. }

The total cloud's VOD varies by only \mg{0.014, that is 1.3\%,} after varying the filter configuration of the Raman retrieval.  The difference between the Raman line inversions with $\vod_{355}=1.07\pm0.01$ and the iterative Klett inversion of the elastic lines with $\vod_{355}=1.003\pm 0.007$ and $\vod_{532}=0.89\pm 0.06$ exceed the uncertainty of the first by more than two standard deviations and \mg{may be attributed to the accuracy of the MS corrections, which are not included in the VOD uncertainty estimate}.
Moreover, the observed deviations may be influenced by the preliminary nature of the test data, which involved small residual baseline oscillations and signal leakage from the 355~nm into the 387~nm line due to a provider issue with the interference filter. Although corrected by analysis, this may have added an additional small bias to the Raman retrieval. \mg{Corrective actions will be applied from now on that involve the doubling of the interference filters in front of the 387~nm channel, which will grant an overall rejection factor of at least  $10^{10}$. This will solve that issue by hardware~\cite{Vasileiadis2026} in future data taken.} 
Note also that in this particular data set, the second Raman line at 607~nm was unavailable, however present on other nights~\cite{Vasileiadis2026}. 

\mg{After MS correction, the iterative Klett inversions have yielded LIDAR ratios of around 25~sr (355~nm) and 18~sr (532~nm), compatible with a water-droplet cloud~\cite{Ansmann1992}. }

Given the fact that this is the first time that the LPP analysis has been tested on a real data set from the MRL, the coincidence in retrieved VAODs is already remarkable and provides great confidence in that the accuracy of VAODs can be independently assessed with one Raman LIDAR alone, by comparison between the retrievals from different elastic and Raman lines.

\section{Conclusions}

The LPP now processes Montpellier data through the chain developed for the pathfinder Barcelona Raman LIDAR~\cite{Ballester:2025}. It integrates file handling, MDP retrieval and diagnostics with robust backgrounds, signal gluing, dynamic rebinning, \mg{MS corrections} and layer inversion. This new study couples signal smoothing to asymmetric low-count uncertainties, \mg{introduces a new MS correction module} and tests 40 filter settings.

For the OHP example, Raman and elastic channels reconstruct a layer near 5.3~km. The retrieved Raman VOD, \mg{after MS corrections}, is \mg{$1.074\pm0.014$} for 355~nm, compared with elastic values of \mg{$1.0025\pm0.0066$} for 355~nm and \mg{$0.893\pm 0.055$} for 532~nm, where the latter two have been obtained from iterative Klett inversions. This provides an internal closure for a cloud-like layer and allows for independent cross-checks of the accuracy of the retrievals.  

Operational validation requires more profiles with the final LIDAR designs \mg{and extensive accuracy testing with larger sets of simulated data}.   

\section*{Acknowledgments}

This project has received funding from the European Union’s Horizon Europe Research and Innovation Programme under Grant Agreement No 101131928; by the Spanish grants PID2022-139117NB-C41 and PID2022-139117NB-C43, funded by MCIN/AEI/10.13039/501100011033/FEDER, UE. M.D. acknowledges funds from the 2012 “Bando Giovani Studiosi” of the University of Padova. 

We would like to thank the internal proceedings reviewer for very useful comments that significantly improved the manuscript.

\end{document}